\documentclass[manuscript,screen,nonacm]{acmart}
\usepackage{subcaption}
\usepackage{multirow}
\usepackage{tabularx}
\usepackage[utf8]{inputenc}
\usepackage{CJKutf8}
\usepackage{caption}
\usepackage{graphicx}
\usepackage{makecell}
\usepackage{capt-of}
\usepackage{tipa}
\usepackage{newunicodechar}
\newunicodechar{ɪ}{{\fontfamily{cmr}\selectfont\textipa{I}}}
\newunicodechar{ː}{{\fontfamily{cmr}\selectfont\textipa{:}}}
\usepackage{xcolor}
\usepackage{xspace}
\newcommand{\Systemname}{\textit{HushCast}\xspace}

\AtBeginDocument{%
  }

\setcopyright{acmlicensed}
\copyrightyear{2018}
\acmYear{2018}
\acmDOI{XXXXXXX.XXXXXXX}
\acmConference[Conference acronym 'XX]{Make sure to enter the correct
  conference title from your rights confirmation email}{June 03--05,
  2018}{Woodstock, NY}
\acmISBN{978-1-4503-XXXX-X/2018/06}

\begin{document}

\title{Can your glasses ``hear'' your silently mouthed commands?}

\author{Simeng Huang}
\email{26482169@life.hkbu.edu.hk}
\affiliation{%
  \institution{Hong Kong Baptist University}
  \city{HongKong}
  \country{China}
}

\author{Fengliang He}
\affiliation{%
  \institution{Hong Kong Baptist University}
  \city{HongKong}
  \country{China}
  }
  
\author{Xiubin Fan}
\affiliation{%
  \institution{Beijing Normal-Hong Kong Baptist University}
  \city{Zhu Hai}
  \country{China}
}

\author{Xiangyu Xu}
\affiliation{%
  \institution{Southeast University}
  \city{Nan Jing}
  \country{China} 
}

\author{Jiadi Yu}
\affiliation{%
  \institution{Shanghai Jiao Tong University}
  \city{Shang Hai}
  \country{China}
}

\author{Hong-Ning Dai}
\affiliation{%
  \institution{Hong Kong Baptist University}
  \city{HongKong}
  \country{China}
  }

\renewcommand{\shortauthors}{Huang et al.}

\begin{abstract}
Silent command input can achieve hands-free control on smart glasses, serving as an important alternative to voice commands when speaking is annoying or may reveal private information. In this paper, we investigate whether the glasses' built-in inertial measurement unit (IMU) can recognize silently mouthed commands, despite its distance from the articulators and the weak motion cues reaching the glasses' frame. Inspired by the theoretical perspective in articulatory phonology and empirical observations, we propose \Systemname, a novel silent command recognition system for commercial smart glasses. \Systemname models a command as a sequence of motion intervals. It uses two-stage segmentation to locate these intervals and combines axis-weighted waveform and spectral representations with motion statistics within and across intervals. Our preliminary analysis suggests that local motion patterns vary with word context and that their energy spans multiple frequency bands. We implement \Systemname on commercial smart glasses and evaluate it on 15,600 recordings from 35 participants, covering separate English and Mandarin command sets with 12 and 10 commands, respectively. With a separate model trained for each participant, \Systemname achieves a mean Top-1 accuracy of 95.2 $\pm$ 2.4\% for English and 95.2 $\pm$ 2.8\% for Mandarin. Moreover, \Systemname takes approximately 164–188 ms to process a recorded input on-device, excluding acquisition. These results demonstrate that, under the evaluated conditions, motion captured by a commercial glasses frame contains sufficient information to recognize the tested silent commands.

\end{abstract}




\maketitle

\section{Introduction}
\label{sec:Intro}
Recently, we have been witnessing the rise of smart glasses in the commercial market~\cite{10.1145/3769094}. Smart glasses overlay digital content onto the real world and provide users with new, impressive features such as photographs, media playback, voice assistants, and live translation~\cite{AIPoweredSmartGlasses2026, EverydayUsesAI, HowUseVoice2023,10.1145/3772363.3798378}. Voice commands offer hands-free control of smart glasses without reaching for the device. However, voice input may be inappropriate in shared environments. For example, voicing a command may disturb other readers in a quiet library, interrupt a meeting, or reveal its command content to nearby others in public places~\cite{pandeyAcceptabilitySpeechSilent2021, easwaramoorthyPrivacyVoicePublic2015}. Moreover, background ambient noise may also reduce the reliability of voice recognition~\cite{srivastavaMuteItJawMotion2022}. Therefore, smart glasses require a silent speech command input approach, which allows users to interact with devices by mouthing commands without producing audible speech.

Existing silent speech interfaces measure the physical activity associated with articulation. EchoSpeech probes facial motion using acoustic signals emitted from eyewear~\cite{zhangEchoSpeechContinuousSilent2023}, while EarSSR measures changes in ear canal shape using earphone speakers and microphones~\cite{sunEarSSRSilentSpeech2024}. Electromyography (EMG) records muscle activity through electrodes, including dry electrodes placed on the face~\cite{dongElectromyogramBasedLipReadingUnobtrusive2023} and textile electrodes integrated into headphones~\cite{tangWirelessSilentSpeech}. These acoustic and EMG systems require additional sensing elements positioned near the relevant facial or auditory structures. Beyond these approaches, inertial sensing offers an alternative, though most prior inertial sensing systems still rely on externally attached sensors. For example, MuteIt uses two inertial measurement units (IMUs) on a prototype ear hook, placing one near the temporomandibular joint to capture jaw motion and using the other as a reference for head movement~\cite{srivastavaMuteItJawMotion2022}. However, the two-IMU layout has not been widely adopted in most commercial off-the-shelf (COTS) smart glasses. Instead, many of them have adopted a single-IMU layout (deployed one frame of the glasses), including 2023 Ray-Ban Meta~\cite{wellsennRayBanMetaTeardown}, RayNeo V3~\cite{audio52RayNeoV3Teardown2025}, RayNeo X3 Pro~\cite{rayneoX3ProTeardownVideo}, XREAL One~\cite{xrealOneTeardownVideo}, Xiaomi AI Glasses~\cite{audio52XiaomiAIGlassesTeardown2025} and the Rokid Glasses~\cite{rokidGlassesDevelopment2026} (used in this work). 
This intrinsic single-IMU design of COTS smart glasses raises the question: \textit{whether the IMU already built into commercial smart glasses can capture enough motion, from its frame-determined position, to recognize silently mouthed commands without additional hardware}.

\begin{figure}[t]
    \centering
    \includegraphics[width=0.95\textwidth]{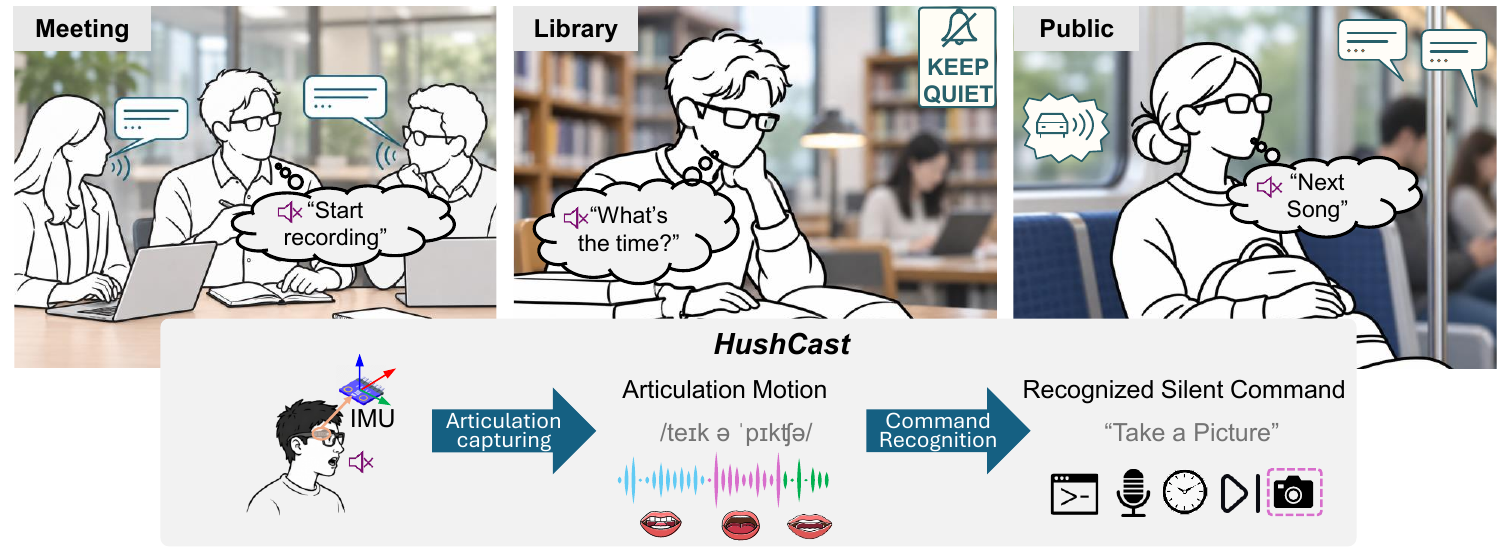}
    \caption{Overview of \Systemname and potential application scenarios.}
    \Description{The upper panel illustrates three potential application scenarios: in a quiet library, during a meeting, and on noisy public transport. The lower panel shows a glasses-mounted IMU capturing articulation-related motion and \Systemname recognizing the silently mouthed command ``Take A Picture''.}
    \label{fig:chapter1_fig1}
\end{figure}

We present \Systemname, a system that recognizes short, silently mouthed commands by leveraging the IMU built into commercial smart glasses to measure human motion during command articulation. We focus on device-control tasks such as pausing playback, changing tracks, and adjusting volume, summarized from the above mainstream commercial products. In a nutshell, when a user mouths a command, articulation-related movements are transmitted to the glasses' frame through contact with the face and captured by the IMU. \Systemname organizes the recorded motion into articulation intervals. It uses patterns within each interval and differences between intervals to identify a command from a predefined set. The system runs on the glasses without introducing additional sensing hardware. Fig.~\ref{fig:chapter1_fig1} illustrates the conceptual idea of \Systemname's articulation recognition and its potential applications.

Recognizing silently mouthed commands using the built-in IMU of commercial smart glasses presents three key challenges. C1) \textit{Limited and uneven sensing of articulatory motion}. Unlike dedicated sensors positioned near the primary articulators, the glasses-mounted IMU captures articulation-related movements indirectly through the glasses frame. Such indirect sensing provides limited motion information, whose strength and informativeness may differ across sensing axes and vary with articulation patterns and glasses placement. As a result, it is challenging to effectively exploit these uneven sensing responses. C2) \textit{Localizing subtle articulation amid background motion}. Since articulation-induced movements are often weak relative to other motions captured by the IMU, it is difficult to distinguish meaningful articulation activity from background fluctuations. Moreover, differences in articulation rhythm and pauses can produce multiple motion intervals with varying durations and indistinct boundaries. These factors complicate the reliable identification and localization of articulation-related intervals within continuous recordings. C3) \textit{Modeling complex and context-dependent articulatory motion}. Since silent articulation involves coordinated and overlapping movements of multiple articulators, local motion patterns often vary with their surrounding articulation. Furthermore, the observed motion exhibits complementary temporal and spectral characteristics, which cannot be fully described by isolated intervals. As a result, recognizing commands requires capturing both the internal dynamics of individual intervals and their relationships across successive intervals.

Our approach integrates articulation localization, recording-adaptive channel weighting, and context-aware motion representation to address these challenges. It is informed by our analyses of IMU signals recorded at the glasses frame inspired by Articulatory Phonology (AP)~\cite{browmanArticulatoryPhonologyOverview1992}, which describes speech production through gestures that develop and overlap over time. {S1}) To account for uneven sensing responses (tackling C1),  we introduce Feature-aware Adaptive Channel Recalibration (FACR) to adapt each sensing axis's contribution to the current recording. It derives channel weights from spectral descriptors of the articulation intervals identified by the segmentation module. These weights recalibrate the segmented motion before feature extraction. {S2}) To localize subtle articulation amid background motion, we introduce two-stage articulation segmentation (TAS) to identify candidate regions from spectral activity. It then refines their boundaries using changes in local variance. The resulting intervals accommodate differences in articulation rhythm and pauses while preserving their temporal order, thereby addressing C2. {S3}) To represent context-dependent articulatory motion, motion-context representation integration (MCRI) captures both local dynamics and relationships between successive intervals. Waveform and spectral encoders characterize complementary aspects of motion within intervals. A statistical branch summarizes motion energy within intervals and changes between successive intervals. These three representations are synthesized for command classification, thereby addressing C3.

We evaluated \Systemname with 15,600 recordings from 35 participants, comprising 20 participants who performed 12 English commands, and 15 who performed 10 Mandarin commands. With a separate model trained for each participant, mean Top-1 accuracy reached 95.2\% for English and 95.2\% for Mandarin under the seated collection protocol. Ablation experiments showed lower accuracy when articulation segmentation or channel recalibration was removed. Combining the three representation branches achieved the highest mean accuracy in both language groups. We also examined recognition during body movement and acoustic noise playback. Moreover, processing a recorded input on the glasses took approximately 164--188 ms, excluding acquisition.

This work makes the following contributions:

\begin{itemize}
    \item We investigate whether motion recorded at the existing IMU position in commercial smart glasses can support the recognition of silently mouthed commands. Our feasibility analyses characterize how local motion varies with word context and how its energy is distributed across frequency bands.

    \item We design \Systemname to represent commands as ordered articulation intervals. It combines local motion dynamics with energy and spectral features within and across intervals. Channel recalibration adjusts the contribution of each sensing axis to this representation.

    \item We evaluate \Systemname on 15,600 recordings from 35 participants, with 20 participants using English commands and 15 participants using Mandarin commands. With participant-specific models, \Systemname achieves a mean Top-1 accuracy under the seated protocol of 95.2\% for English and 95.2\% for Mandarin. We also assess recognition during body movement and acoustic-noise playback, and measure on-glasses processing latency at approximately 164--188 ms, excluding acquisition. To support reproducibility of this research, we make the de-identified dataset, source code, and experimental results available through an anonymous repository: \url{https://anonymous.4open.science/r/hushcast-6651/}. 
\end{itemize}

\section{Background and Feasibility Study}
\label{sec:articulatory_basis}

\begin{figure*}[t]
    \centering
    \includegraphics[width=0.95\textwidth]{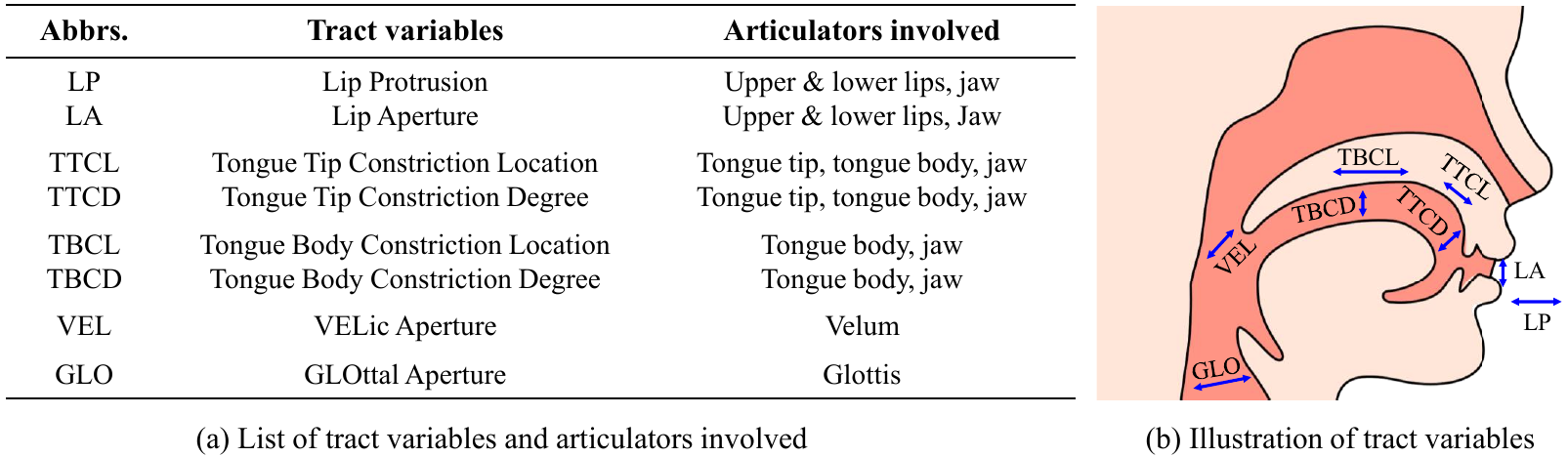}
  
    \caption{
        Tract variables in AP. (a) Variable definitions and articulators involved. (b) Locations of the eight variables in the vocal tract.
    }
    \Description{
        Illustration of eight tract variables used in Articulatory Phonology. LP denotes lip protrusion, LA denotes lip aperture, TTCL and TTCD denote tongue tip constriction location and degree, TBCL and TBCD denote tongue body constriction location and degree, VEL denotes velic aperture, and GLO denotes glottal aperture.
    }
    \label{fig:tractvariable}
\end{figure*}

Silent articulation involves movements that may reach the smart glasses' frame through contact with the human face. The embedded IMU in the smart glasses enables the measurement of these articulation-induced movements. To this end, we first introduce the speech production theory, which relates this motion to the temporal organization of articulation, and then examine what remains observable at the glasses. The preliminary feasibility study will guide the design of our \Systemname. For the empirical analyses, we collected six-axis IMU data at 500 Hz from three seated participants wearing Rokid Glasses as they performed oral actions or silently mouthed target words. We filtered the recordings to reduce sensor noise and slow drift. The displayed axis is identified in each plot.

\subsection{Articulatory Background}

\label{subsec:articulatory_basis}

\textbf{Articulatory Coordination.} Speech production coordinates articulatory movements (namely gestures) over time. In Articulatory Phonology (AP)~\cite{browmanArticulatoryPhonologyOverview1992}, each gesture describes an action of the vocal tract, such as forming a lip closure or a tongue constriction. Gestures developing over an interval may overlap with those around them. This articulatory coordination gives rise to \textit{coarticulation}, which is the movement associated with a speech sound depending on its context~\cite{fowlerCoordinationCoarticulationSpeech1993}. Silent mouthing closely involves this coordination of the articulators, which are the anatomical structures whose movements or configurations shape the vocal tract during speech, including the lips, tongue, jaw, velum, and laryngeal structures. AP describes the changing configuration of the vocal tract through tract variables. Fig.~\ref{fig:tractvariable} illustrates eight such articulatory variables.

\begin{figure*}[t]
    \centering
    \includegraphics[width=0.95\textwidth]{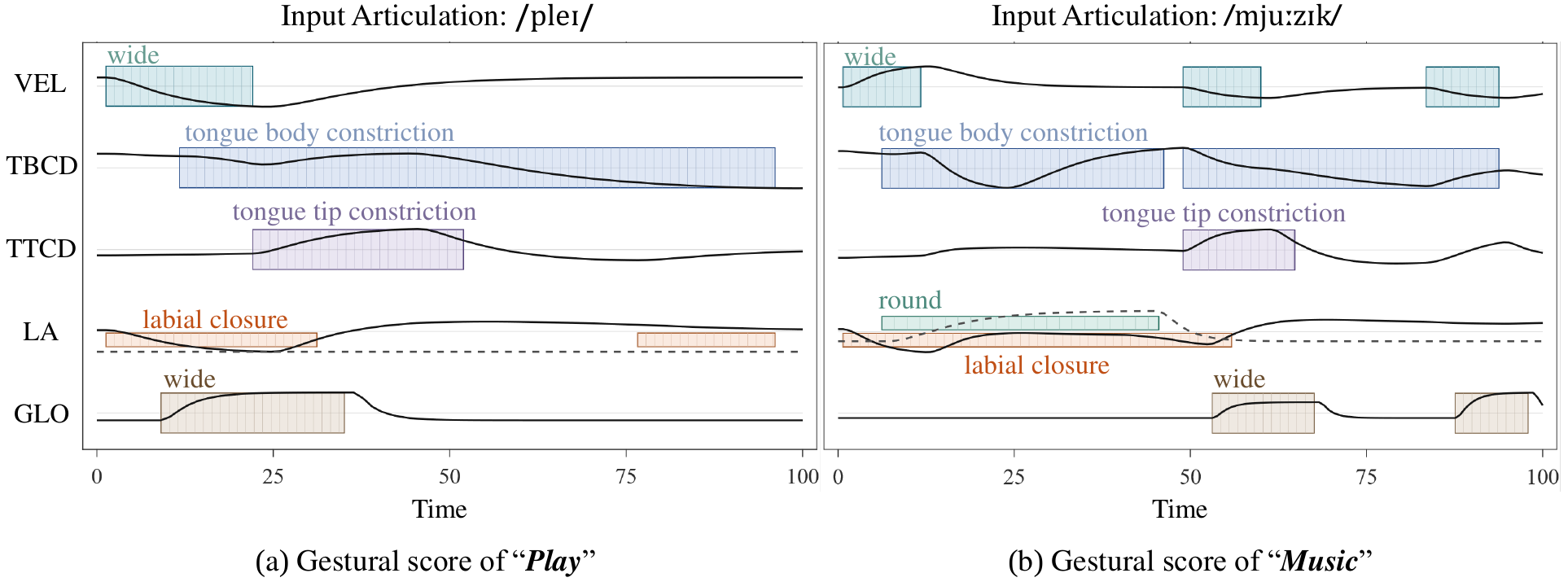}

    \caption{
        Simulated gestural scores generated by the TADA toolbox for English words (a) ``Play'' (/pleɪ/)  and (b) ``Music'' (/mjuːzɪk/), in which shaded regions indicate gesture activation, while the curves show the corresponding trajectories of tract variables. 
    }
    \Description{
        Two panels show simulated gestural scores for ``Play'' and ``Music'' separately. Rows depict velic aperture, tongue body constriction degree, tongue tip constriction degree, lip aperture, and glottal aperture. Shaded activation intervals overlap, and curves show the corresponding trajectories.
    }
    \label{fig:gesturescore}
\end{figure*}

\begin{figure*}[t]
    \centering
    \includegraphics[width=0.95\textwidth]{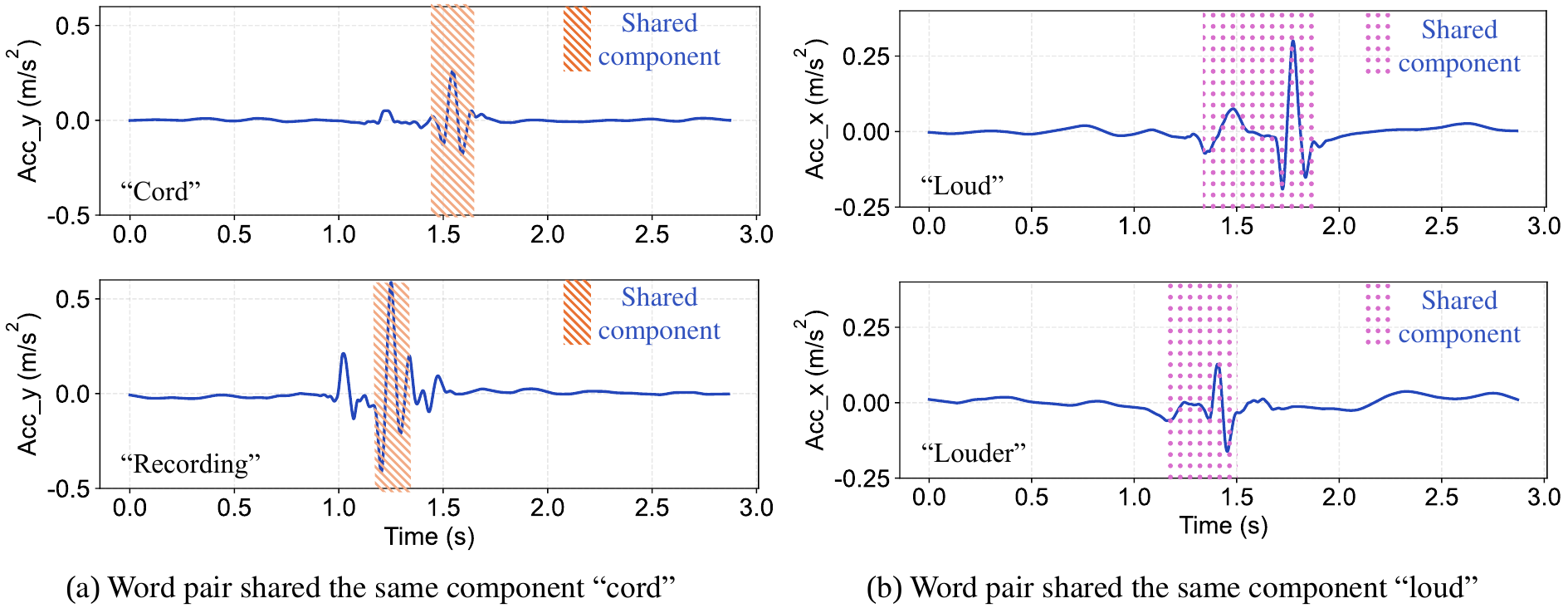}

    \caption{Articulatory motion in word context. Shaded regions highlight related local patterns in ``cord'' and ``recording'', and in ``loud'' and ``louder''. Their appearance and timing vary with the surrounding articulation.}

    \Description{Four acceleration traces are arranged in two columns. The left column compares \textit{cord} with \textit{recording} using the y-axis acceleration, with diagonally hatched regions highlighting oscillatory components near the middle of each recording. The right column compares \textit{loud} with \textit{louder} using the x-axis acceleration, with dotted regions highlighting related patterns. The highlighted component is shorter and occurs later in \textit{cord} than in \textit{recording}, and it differs in magnitude and timing between \textit{loud} and \textit{louder}.}
    \label{fig:study2}
\end{figure*}

\textbf{Coarticulation.} Coarticulation involves temporal coordination and overlap among articulatory gestures. Consequently, the motion associated with a phonetic unit may vary with its context rather than follow a fixed, independent trajectory. We use the TADA toolbox~\cite{nam2004tada} to generate simulated gestural scores for the English words ``Play'' and ``Music'' from our command set, as shown in Fig.~\ref{fig:gesturescore}. These scores illustrate theoretical gestural coordination and overlap, while they do not model the mechanical coupling between the articulators and the glasses frame or predict the resulting IMU signals. Thus, we use the simulation as a conceptual motivation for considering local motion alongside its temporal context, rather than as evidence of how articulation appears in the frame. Separately, Fig.~\ref{fig:study2} presents IMU recordings for the word pairs ``\textit{cord}'' and ``\textit{recording}'', and ``\textit{loud}'' and ``\textit{louder}''. The highlighted local waveform patterns differ in duration and temporal position in the first pair, and in shape and magnitude in the second. These examples illustrate variation in the measured motion across word contexts, although they do not by themselves establish \textit{coarticulation} as its cause. Motivated by the theoretical perspective and these empirical observations, \Systemname represents commands using local motion patterns together with relationships between successive activity intervals. These intervals are detected from the IMU signal and serve as observation units, without assuming that each corresponds to a single articulatory gesture, phoneme, syllable, or word.

\begin{figure*}[t]
    \centering
\includegraphics[width=0.95\textwidth]{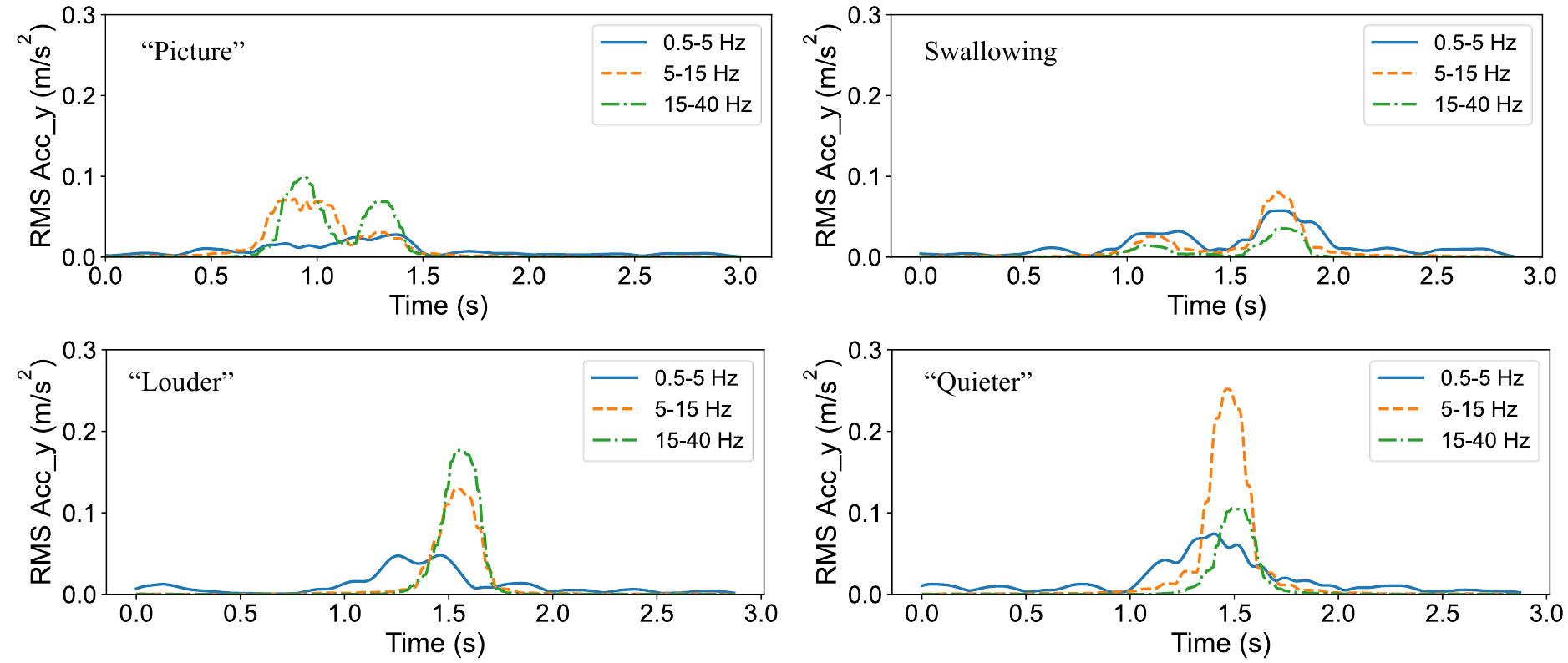}

    \caption{Frequency characteristics of representative IMU recordings for ``Picture'', swallowing, ``Louder'', and ``Quieter''. Each panel shows RMS envelopes in three frequency bands: 0.5--5 Hz, 5--15 Hz, and 15--40 Hz. The examples exhibit different distributions of motion energy across frequency bands and time.}

    \Description{Four panels show RMS envelopes over approximately three seconds for Picture, swallowing, Louder, and Quieter. Each panel contains curves for the 0.5--5 Hz, 5--15 Hz, and 15--40 Hz bands. The ``Picture'' and ``Louder'' example has a prominent 15--40 Hz peak, while the "Quieter" example has its largest peak in the 5--15 Hz band. ``Swallowing'' has responses in all three bands.}
    \label{fig:study3}
\end{figure*}

\textbf{Frequency Structure.} We characterized the recorded motion at different time scales across three empirically selected frequency bands: 0.5--5 Hz, 5--15 Hz, and 15--40 Hz. Fig.~\ref{fig:study3} shows the corresponding root mean square (RMS) envelopes for the English words ``\textit{Picture}'', ``\textit{Louder}'', and ``\textit{Quieter}'', as well as the swallowing action. The examples show different distributions of motion across the bands. ``\textit{Picture}'' and ``\textit{Louder}'' both have their highest peaks in the 15--40 Hz band. For ``\textit{Quieter}'', the strongest peak occurs in the 5--15 Hz band. Swallowing produces localized responses in all three bands. Together, these patterns show that the recorded motion contains variation at multiple time scales. Muscle contraction can generate mechanical oscillations, which are studied using \textit{Mechanomyography}~\cite{islamMechanomyographySensorDevelopment2013}. Related work such as InMyFace further demonstrates the use of combined inertial and mechanomyographic sensing for facial activity recognition~\cite{belloInMyFaceInertialMechanomyographybased2023}. These studies indicate that activity associated with muscle contraction may contribute to higher-frequency motion transmitted to the glasses frame. The observed variation across bands motivates us to investigate spectral structure alongside the temporal waveform.

\subsection{Feasibility Study}

\label{subsec:feasibility_study}

\begin{figure*}[t]
    \centering
    \includegraphics[width=0.95\textwidth]{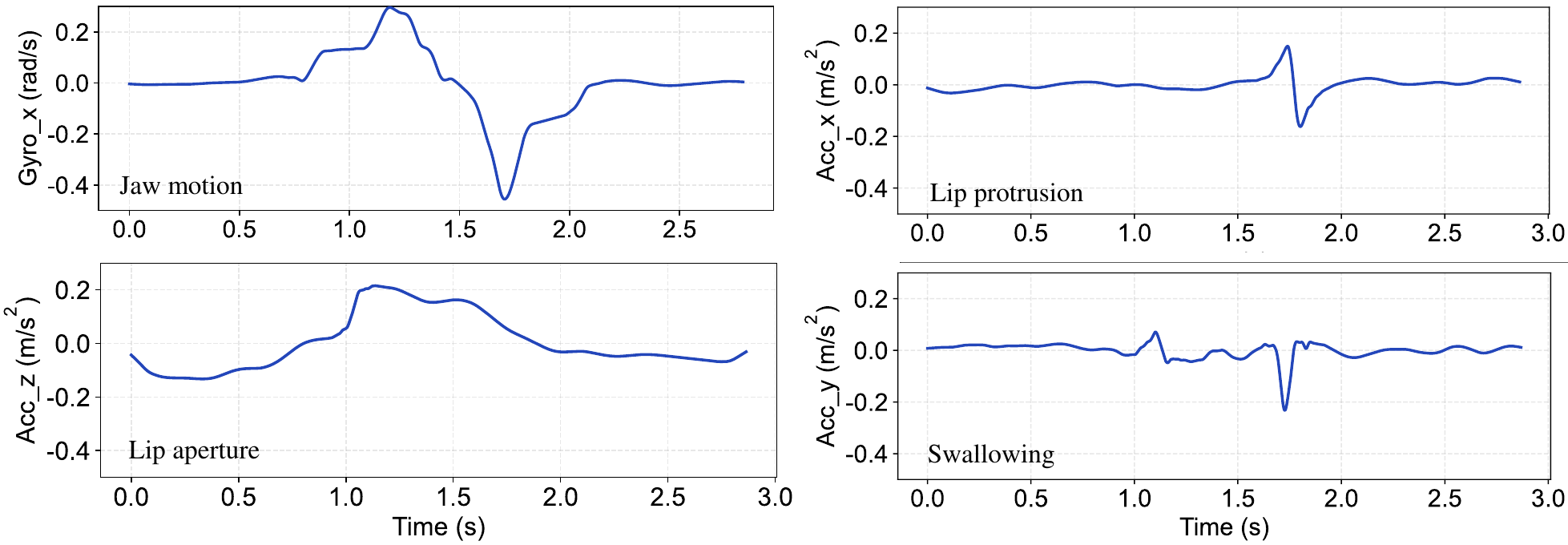}
    
    \caption{Representative IMU responses to four isolated orofacial actions performed while wearing the glasses. Each panel shows an informative sensing axis for jaw motion, lip protrusion, lip aperture, or swallowing. The distinct temporal signatures suggest that the IMU can partially capture motions associated with silent articulation.}

    \Description{Four subplots of IMU temporal signals. Jaw motion, shown using the x-axis gyroscope signal, produces a broad positive excursion followed by a larger negative excursion. Lip protrusion produces a short wave from positive to negative acceleration transient. Lip aperture exhibits a slower, sustained rise and fall, whereas swallowing produces a brief negative acceleration peak preceded by smaller fluctuations. The panels use different sensing axes and vertical scales.}
    \label{fig:study1}
\end{figure*}

\textbf{Distinguishable Oral Motion.} We examined the IMU responses to four oral actions: jaw motion, lip protrusion, lip aperture, and swallowing. Fig.~\ref{fig:study1} shows a visible response for each action. Jaw motion produces a broad excursion in the gyroscope signal. Lip protrusion appears as a brief acceleration transient, while lip aperture produces a slower rise and fall. Swallowing also yields a localized response. The different temporal signatures suggest that oral actions can produce distinguishable motion patterns at the glasses. The examples provide a partial view of oral motion across different sensing axes. Their visibility relies on mechanical coupling to the frame and the direction in which the IMU measures motion. This motivates us to integrate the measured signals across axes while allowing their contributions to vary.

\textbf{Design Implications.} Articulatory coordination motivates examining local motion together with the surrounding articulation, representing a command phrase as an ordered sequence of activity intervals. An interval may contain one word or several words articulated continuously, depending on the user's phrasing. We use intervals as observation units, preserving motion within each interval and the temporal order of the intervals. Spectral statistics describe how energy is distributed within an interval and how energy and spectral centroid change between adjacent intervals. The responses differ across sensing axes. We therefore adjust channel weights for each recording. The variation across frequency bands supports examining spectral distributions alongside the waveform. These choices guide the representation used by \Systemname in the following section.

\section{System Design}
\label{sec:system}

\subsection{System Overview}
\label{subsec:system_overview}

\begin{figure}[htbp]
    \centering
    \includegraphics[width=0.85\textwidth]{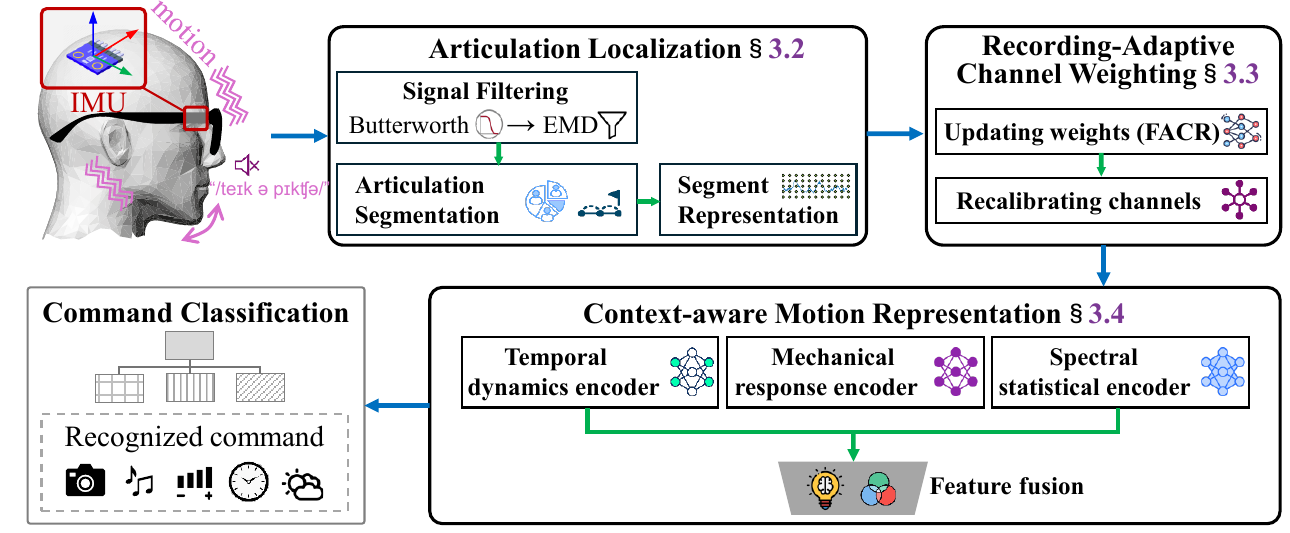}
    \caption{Overview of \Systemname, in which IMU recordings pass through the Butterworth filter, EMD filter, and TAS preprocessing, followed by channel recalibration. Temporal, mechanical-response, and spectral-statistical encoders extract features to be fused for final command classification.}
    \label{fig: system}
    \Description{A head-worn smart glasses user supplies IMU data to a preprocessing block containing a Butterworth filter, an EMD filter, and TAS. Arrows lead to channel recalibration, then three feature encoders and feature fusion, and finally a command classifier with device-function icons.}
\end{figure}

In a nutshell, \Systemname processes an IMU recording acquired over a fixed window and predicts a command from a predefined set. Fig.~\ref{fig: system} depicts the pipeline. First, \Systemname reduces background variation by signal filtering and locates candidate articulation intervals by TAS. As a result, the intervals are arranged in temporal order as segment slots. Second, \Systemname adjusts the contribution of each sensing channel by the FACR module. Third, \Systemname leverages  the MCRI module 
to synthesize representations from the retained motion, including temporal dynamics, mechanical response, and spectral statistical encoders. Finally, \Systemname achieves the silent command classification. 

\subsection{Articulation Localization}

A fixed recording window captures motion before and after a command is mouthed. \Systemname first suppresses slow background variation, then locates intervals containing concentrated activity. The resulting sequence preserves the intervals' temporal order and the motion patterns within each interval for recognition.

\begin{figure}[t]
    \centering
    \includegraphics[width=0.95\textwidth]{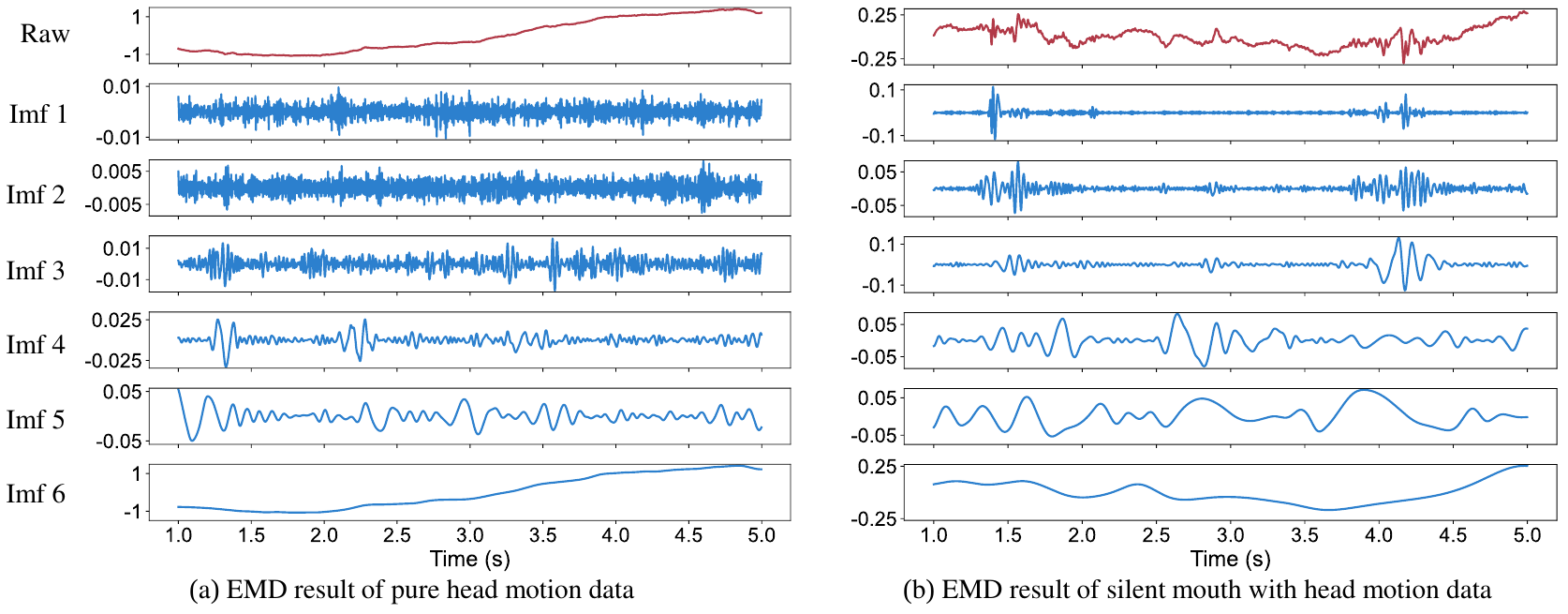}
    \caption{EMD examples for (a) head movement and (b) silent articulation accompanied by head movement. Each column shows the raw signal and six IMFs. The articulation example exhibits localized fluctuations in several higher-frequency components.}
    \Description{Two columns compare head movement with silent articulation accompanied by head movement. Each column contains a red raw-signal trace followed by six blue traces labeled IMF 1 through IMF 6. Localized fluctuations are visible in several IMF traces in the articulation example. Vertical scales differ between rows.}
    \label{fig: EMD_comparison}
\end{figure}

\textbf{Signal Filtering.} We process each accelerometer and gyroscope axis independently. First, bandpass filtering attenuates sensor drift and components outside the analyzed frequency range. Then, we apply empirical mode decomposition (EMD), which decomposes the filtered signal into intrinsic mode functions (IMFs) and a residual. Under the decomposition settings used in our analysis, inspection indicates that the residual and the last two IMFs primarily capture slow background variation. We exclude these components and reconstruct the conditioned signal by summing the remaining IMFs. Fig. \ref{fig: EMD_comparison} compares the EMD decomposition of head movement alone with that of silent articulation accompanied by head movement. Both examples contain slow background variation, whereas the latter also exhibits localized activity in the retained components.

\textbf{Two-Stage Articulation Segmentation.} After signal conditioning, TAS identifies articulation intervals in two stages. The first stage uses spectral activity to locate coarse candidate regions. Segmentation operates on the conditioned acceleration magnitude, denoted by $m[n]$, which represents local motion intensity. We compute its spectral representation and sum its power across the analyzed frequency bins in each frame as follows:
\begin{equation}
    E[\tau]=\sum_{f\in\mathcal{F}}P_m(f,\tau),
\end{equation}
where $P_m(f,\tau)$ is the spectral power of $m[n]$ at frequency bin $f$ and frame $\tau$, and $\mathcal{F}$ is the set of analyzed frequency bins. The resulting spectral activity score $E[\tau]$ is used to identify candidate articulation activity. A coarse interval is formed around each detected energy peak by extending in both directions until the activity score falls below a fixed fraction of the peak value.
The second stage refines the interval boundaries using changes in local motion variance. Let $V[n]$ denote the variance of $m[n]$ within a short sliding window at sample $n$. Boundary evidence is obtained from the absolute first difference of this variance:
\begin{equation}
    \Delta V[n]=\left|V[n]-V[n-1]\right|.
\end{equation}
We identify a change point when $\Delta V[n]$ exceeds the threshold. From each coarse boundary, we search outward within a bounded neighborhood and follow the nearest group of change points, stopping when the gap between successive points exceeds a predefined limit. Herein, changes near each coarse interval refine its onset and offset. The resulting intervals retain their temporal order for subsequent representation construction.

\begin{figure}[t]
    \centering
    \includegraphics[width=0.95\textwidth]{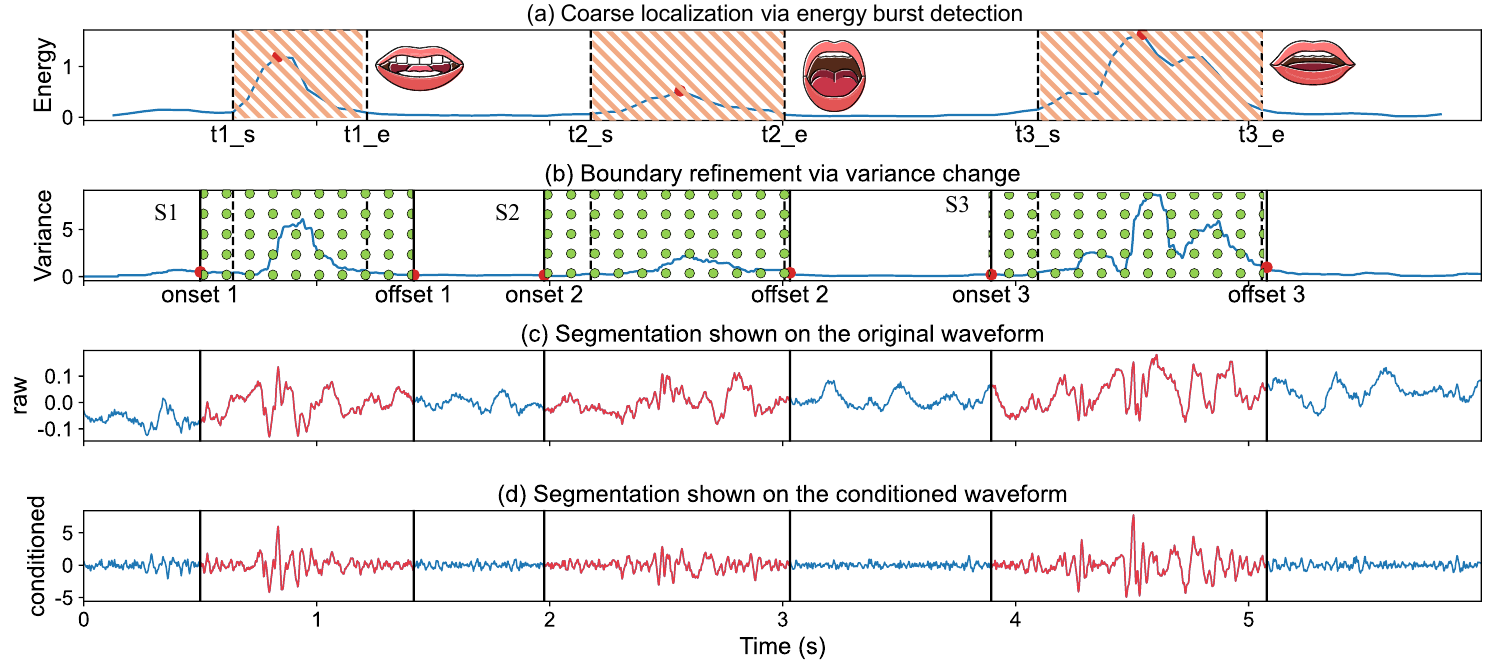}
    \caption{Illustration of TAS. (a) An energy trace with detected peaks and hatched coarse intervals. (b) A local-variance trace with refined intervals and onset/offset markers. (c) The selected intervals on the original waveform. (d) The same intervals on the conditioned waveform. The selected waveform portions are shown in red.}
    \Description{Four panels illustrate TAS. Panel a contains an energy trace, red peak markers, orange hatched intervals, and mouth illustrations. Panel b contains a variance trace, green dotted intervals, and red onset/offset markers. Panels c and d show the selected intervals in red on the original and conditioned waveforms, respectively. Other portions are blue.}
    \label{fig:TAS}
\end{figure}

\textbf{Segment Representation.} Fig.~\ref{fig:TAS} shows the coarse intervals and boundary refinement, with the final intervals overlaid on the original and conditioned waveforms. TAS returns $N$ articulation intervals following each participant's phrasing. For example, ``Take A Picture'' may be segmented as ``TakeA--Picture'' or ``Take--A--Picture''. Participants keep the same phrasing when repeating a command during collection. We allocate $M$ segment slots, where $M$ is the largest word count among the English commands or the largest character count among the Mandarin commands. A recording with $N>M$ is marked as anomalous. If $N<M$, the remaining slots are padded. A binary mask $\mathbf{b}$ marks valid intervals with $b_i=1$ and padded slots with $b_i=0$. Each interval is padded to a common length without temporal resampling. The representation preserves interval durations and temporal order. Gaps and absolute positions in the recording are omitted. The resulting waveform tensor is $\mathbf{X}\in\mathbb{R}^{M\times C\times L}$, where $C$ is the number of IMU input channels and $L$ is the padded segment length in samples.

\subsection{Recording-Adaptive Channel Weighting}

The oral actions in Section~\ref{subsec:feasibility_study} produce visible responses on different sensing axes. The contribution of each axis may also vary with a person's articulation and how the glasses are worn. To account for this variation, FACR computes the channel weights for each recording before feature extraction.
As shown in Fig.~\ref{fig:mcri_training}, FACR takes the segmented tensor $\mathbf{X}$ and validity mask $\mathbf{b}$ as input. For each channel, it summarizes the spectral distribution across valid segments, excluding padded slots through the mask. The resulting channel descriptors are concatenated into a sample descriptor $\mathbf{d}$. A lightweight mapping $g(\cdot) $converts $\mathbf{d}$ into a channel-weight vector $\mathbf{a}=(a_1,\ldots,a_C)^\top\in[0,1]^C$, where $C$ is the number of input channels and $a_c$ is the weight assigned to channel $c$. Each weight is shared across all valid segments and time samples in the recording. The mapping consists of an MLP followed by an element-wise sigmoid:
\begin{equation}
    \mathbf{a}
    = g(\mathbf{d})
    = \sigma\bigl(W_2\delta(W_1\mathbf{d})\bigr),
    \qquad
    \widetilde{X}_{i,c,\ell}
    = a_c X_{i,c,\ell}.
\end{equation}
where $W_1$ and $W_2$ are learned weight matrices, $\delta(\cdot)$ denotes the hidden-layer activation, and $\sigma(\cdot)$ is the sigmoid function. The indices $i$, $c$, and $\ell$ refer to the segment slot, input channel, and sample within a segment, respectively. The recalibrated tensor $\widetilde{\mathbf{X}}$ retains the original segment layout and feeds the three encoders. Classification loss jointly trains the parameters of $g$ and the recognition network.

\subsection{Context-aware Motion Representation}

\textbf{MCRI.} MCRI characterizes commands using motion within each interval and captures relationships between successive intervals. Waveform and spectral features describe local changes at different time scales (as illustrated in Section~\ref{subsec:articulatory_basis}). Spectral statistics summarize energy within each interval and changes in energy and spectral centroid between adjacent intervals. MCRI uses three encoders to process the segmented motion. The temporal encoder processes the recalibrated waveform $\widetilde{\mathbf{X}}$, while the spectral encoder processes $\mathbf{S}=\mathcal{T}(\widetilde{\mathbf{X}})$. Here, $\mathcal{T}(\cdot)$ denotes the time-frequency transform applied separately to each segment and channel, and $\mathbf{S}$ collects the resulting segment spectrograms in their original temporal order. Moreover, the statistical encoder receives the descriptor $\mathbf{u}$ defined below. The validity mask identifies the segments used to construct these representations.

\begin{figure}
    \centering
    \includegraphics[width=0.95\linewidth]{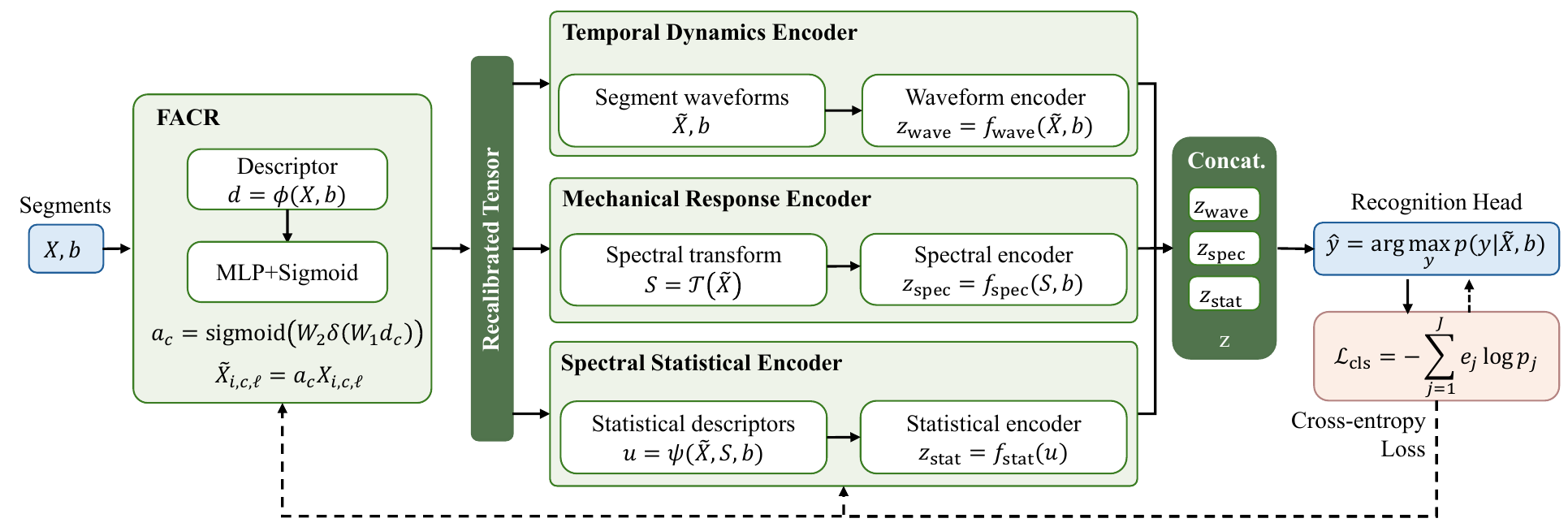}
    \caption{Model architecture and training connections. FACR generates channel weights from descriptors and recalibrates the segmented input. Temporal, spectral, and statistical branches produce embeddings that are concatenated for command recognition. A cross-entropy loss and dashed training-feedback connections are shown below the forward path.}
    \Description{A diagram shows segmented multi-channel IMU input entering a channel recalibration module with a spectral descriptor extractor and an MLP with sigmoid activation. The recalibrated tensor feeds three parallel branches: a waveform encoder, a spectral encoder, and a statistical encoder. The three embeddings are concatenated and passed to a recognition head. A CE loss is connected to the recognition head and upstream modules by dashed training feedback arrows.}
    \label{fig:mcri_training}
\end{figure}

\begin{itemize}
    \item \textbf{Temporal Dynamics Encoder.} The temporal branch captures motion patterns within each segment. A convolutional network extracts local changes in motion from the individual segments. Features from valid slots are aggregated in their original order to form $\mathbf{z}_{\mathrm{wave}}$. The segment mask excludes padded slots from contributing to this representation.

    \item \textbf{Mechanical Response Encoder.} The spectral branch captures the frequency-domain structure in the motion by the IMU. It processes a spectral representation computed separately for each segment and channel. A convolutional network learns local energy distributions and time-frequency patterns that may be difficult to distinguish from the waveform alone. Features from the valid slots are combined to obtain $\mathbf{z}_{\mathrm{spec}}$. 

    \item \textbf{Spectral Statistical Encoder.} The statistical branch extracts ten features from each segment spectrogram: its mean, standard deviation, maximum, mean energy in three equal frequency bands, temporal energy mean and standard deviation, normalized spectral centroid, and $\log(1+E)$ for total spectral energy $E$. Adjacent segments are compared through the log energy ratio, normalized spectral centroid difference, and normalized energy trend. Concatenating these features in temporal order gives $\mathbf{u}$, which an MLP maps to $\mathbf{z}_{\mathrm{stat}}$.
\end{itemize}

\textbf{Representation Fusion and Classification.} The three embeddings are concatenated to form $\mathbf{z}=[\mathbf{z}_{\mathrm{wave}};\mathbf{z}_{\mathrm{spec}};\mathbf{z}_{\mathrm{stat}}]$. An MLP classifier maps this vector to logits, and softmax converts them to command probabilities. The command with the highest probability is selected as the prediction. Cross-entropy (CE) loss jointly trains FACR, the three encoders, and the classifier. Each encoder has its own feature extraction parameters. Fig.~\ref{fig:mcri_training} shows the forward computation with solid arrows and the training feedback with dashed arrows.

\begin{table}[t]
    \caption{Commands used in the two language groups.}
    \label{tab:commands}
    \centering
    \footnotesize
    \setlength{\tabcolsep}{4pt}
    \begin{tabularx}{0.85\linewidth}{@{}l
    >{\raggedright\arraybackslash}X
    >{\raggedright\arraybackslash}X@{}}
        \toprule
        \textbf{Types} & \textbf{English Commands} & \textbf{Mandarin (IPA) Commands} \\
        \midrule
        Camera & ``Take A Picture'' (e1); ``Start Recording'' (e2); ``End Recording'' (e3); ``Finish'' (e4)
            & ``Pai1 Zhao4'' (m1); ``Kai1 Shi3 Lu4 Xiang4'' (m2); ``Jie2 Shu4 Lu4 Xiang4'' (m3) \\
        \addlinespace
        Media & ``Play Music'' (e5); ``Next Song'' (e6); ``Previous Song'' (e7); ``Pause'' (e8)
            & ``Bo1 Fang4'' (m4); ``Xia4 Yi4 Shou3'' (m5) \\
        \addlinespace
        Volume & ``Volume Louder'' (e9); ``Volume Quieter'' (e10)
            & ``Sheng1 Yin1 Da4 Yi4 Dian3'' (m6); ``Sheng1 Yin1 Xiao3 Yi4 Dian3'' (m7) \\
        \addlinespace
        Information & ``Today's Weather'' (e11); ``What's The Time'' (e12)
            & ``Fan3 Hui2'' (m8); ``Xian4 Zai4 Ji3 Dian3'' (m9); ``Sheng4 Yu2 Dian4 Liang4'' (m10) \\
        \bottomrule
    \end{tabularx}
\end{table}

\section{Evaluation}
\label{sec:experiments}

We evaluated \Systemname for participant-specific, closed-set recognition of silently mouthed commands. The evaluation includes 35 participants: 20 performed a 12-command English task, and 15 performed a 10-command Mandarin task, where a separate model was trained for each participant. We first assessed overall recognition performance and examined robustness during head movement and under acoustic noise playback. Then we compared \Systemname with alternative architectures and conducted ablation experiments to assess the contributions of its modules and representative branches. We also evaluated whether an exploratory detector can distinguish other oral activities, and finally measured the system's processing cost on the glasses.

\subsection{Experimental Setup}
\label{sec:setup}

\textbf{Apparatus and Participants.} We implemented \Systemname on Rokid Glasses using an Android software stack. We chose this platform because its single-IMU configuration has been shared by many of COTS smart glasses as mentioned in Section~\ref{sec:Intro}. Moreover, Rokid's developer mode also allows us to deploy the processing pipeline on the glasses~\cite{rokidGlassesDevelopment2026}. The glasses are equipped with a Qualcomm AR1 Gen1 platform,  containing a TDK ICM-42688-P IMU near the front frame. We recorded the IMU's three accelerometer axes and three gyroscope axes at 500 Hz. We recruited 35 adults aged 22--60. The analysis reported herein included 20 English participants and 15 Mandarin participants. Notably, 14 participants in the English group used English daily or at work. Each participant completed one language's command set. We trained a separate recognition model for each participant. The English task and the Mandarin task contained  12 and 10 commands, respectively. The study protocol was approved by the Institutional Review Board (IRB), and all participants provided informed consent and received compensation for their participation.

\textbf{Command Set.} We selected 12 English commands and 10 Mandarin commands, which have been commonly used in most of commercial smart glasses~\cite{AIPoweredSmartGlasses2026, EverydayUsesAI, HowUseVoice2023, MetaCommand, ReyNeoCommand}. They are categorized into four types: (1) camera operation, (2) media playback, (3) volume adjustment, and (4) information queries, as listed in Table \ref{tab:commands}.

\begin{figure}[t]
    \centering
    \includegraphics[width=0.95\linewidth]{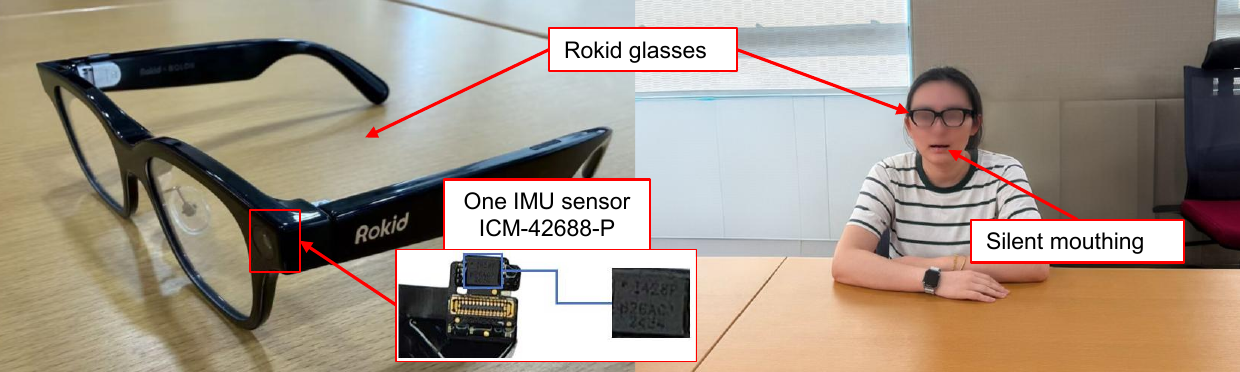}
    \caption{Data collection device and experiment settings.}
    \Description{The left figure shows Rokid glasses used in this work, with an arrow pointing to the built-in IMU near the front hinge. The right figure shows a participant sitting at a table, wearing the glasses, with an arrow indicating silent mouthing.}
    \label{fig:datacollection_setting}
\end{figure}

\textbf{Data Collection.} The main study took place in indoor study rooms, laboratories, and meeting rooms. Participants remained seated and silently mouthed each command with a consistent phrasing pattern, as is shown in Fig.~\ref{fig:datacollection_setting}. A light tap on the glasses initiated a session that automatically collected 15 samples of the same command. Each sample lasted 10 seconds, with an interval between successive recordings. The participant's posture and glasses placement remained approximately unchanged within a session. No additional synchronization gesture was required during articulation. For each command, participants completed three sessions arranged in two collection blocks separated by at least half a day. Participants removed and put on the glasses between sessions. The three sessions yielded 45 candidate recordings per command. A recording was excluded if the participant reported a failed or incorrect attempt, its duration or sampling rate deviated from the collection settings, or the data contained anomalous values or an interruption. Recordings with more detected segments than the command set's slot limit were also marked as anomalous. We retained 40 valid recordings per command. When fewer than five candidates were invalid, we randomly removed additional valid recordings to obtain 40. Eventually, the collected dataset contains 9,600 English recordings ($20\times12\times40$) and 6,000 Mandarin recordings ($15\times10\times40$), totaling 15,600.

\textbf{Training and Evaluation Protocol.} For each participant, we divided recordings into training, validation, and test sets using a 65:15:20 split. We generated the partition once with a fixed random seed before training. We trained models with CE loss and AdamW, using a learning rate of $1\times10^{-3}$, weight decay of $5\times10^{-4}$, batch size of 32, and dropout of 0.3. Training ran for at most 100 epochs. Validation accuracy was measured after each epoch, and we retained the checkpoint with the highest validation accuracy. Early stopping used a patience of 30 epochs, while \texttt{\small ReduceLROnPlateau} reduced the learning rate by a factor of 0.5 after five epochs without validation improvement. We evaluated the selected checkpoint once on the test set. Test results did not inform training or model selection. 

\textbf{Evaluation Metrics.} We use Top-1 accuracy, defined as the proportion of test recordings for which the highest-scoring prediction matches the target command. For each language group and across all 35 participants, we report the mean and sample standard deviation (SD) of participant accuracies, giving each participant equal weight.

\subsection{Overall Performance}
\label{subsec:overall performance}
\begin{figure}[t]
    \centering
    \includegraphics[width=\linewidth]{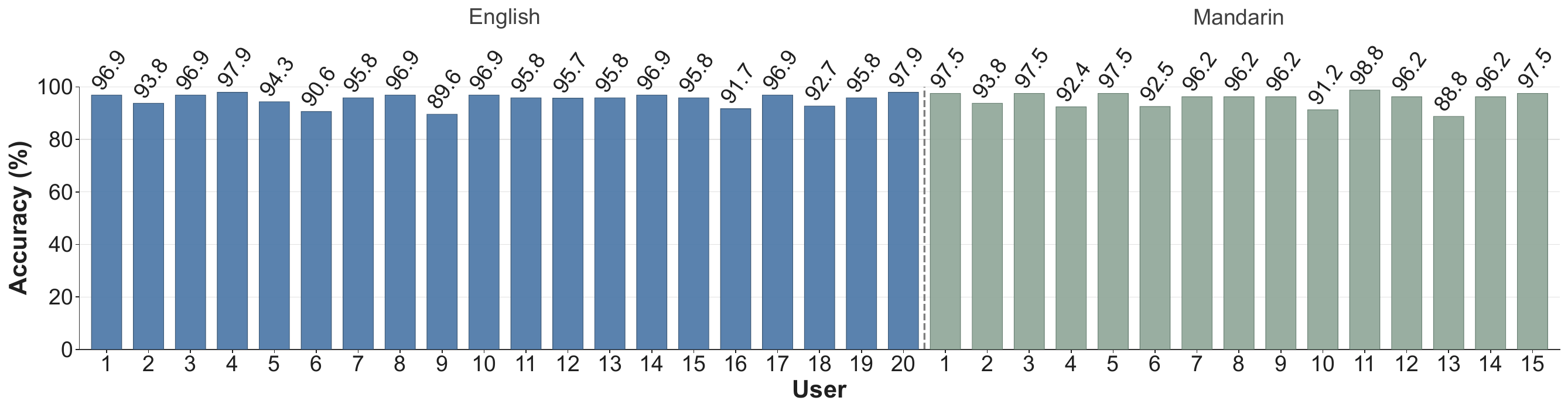}
    \caption{Top-1 recognition accuracy across 20 English and 15 Mandarin participants.}
    \Description{A bar chart shows Top-1 accuracy for 20 English participants and 15 Mandarin participants. Individual values are printed above the bars.}
    \label{fig:main}
\end{figure}

Fig.~\ref{fig:main} reports the Top-1 accuracy of 35 participants across English and Mandarin groups. We observe that \Systemname achieved a mean Top-1 accuracy of 95.2\% across the 35 participants, with an SD of 2.6 percentage points. Notably, the English group achieved 95.2\% (SD: 2.4 points), and the Mandarin group achieved 95.2\% (SD: 2.8 points).  Most accuracies exceeded 95.0\%, with the lowest accuracy no less than 88.8\%. 

\subsection{System Robustness}
\label{subsec:practical conditions}

We then evaluate the robustness of \Systemname under different environmental factors.

\begin{figure}[t]
    \centering
    \begin{subfigure}[t]{0.48\linewidth}
        \centering
        \includegraphics[width=\linewidth]{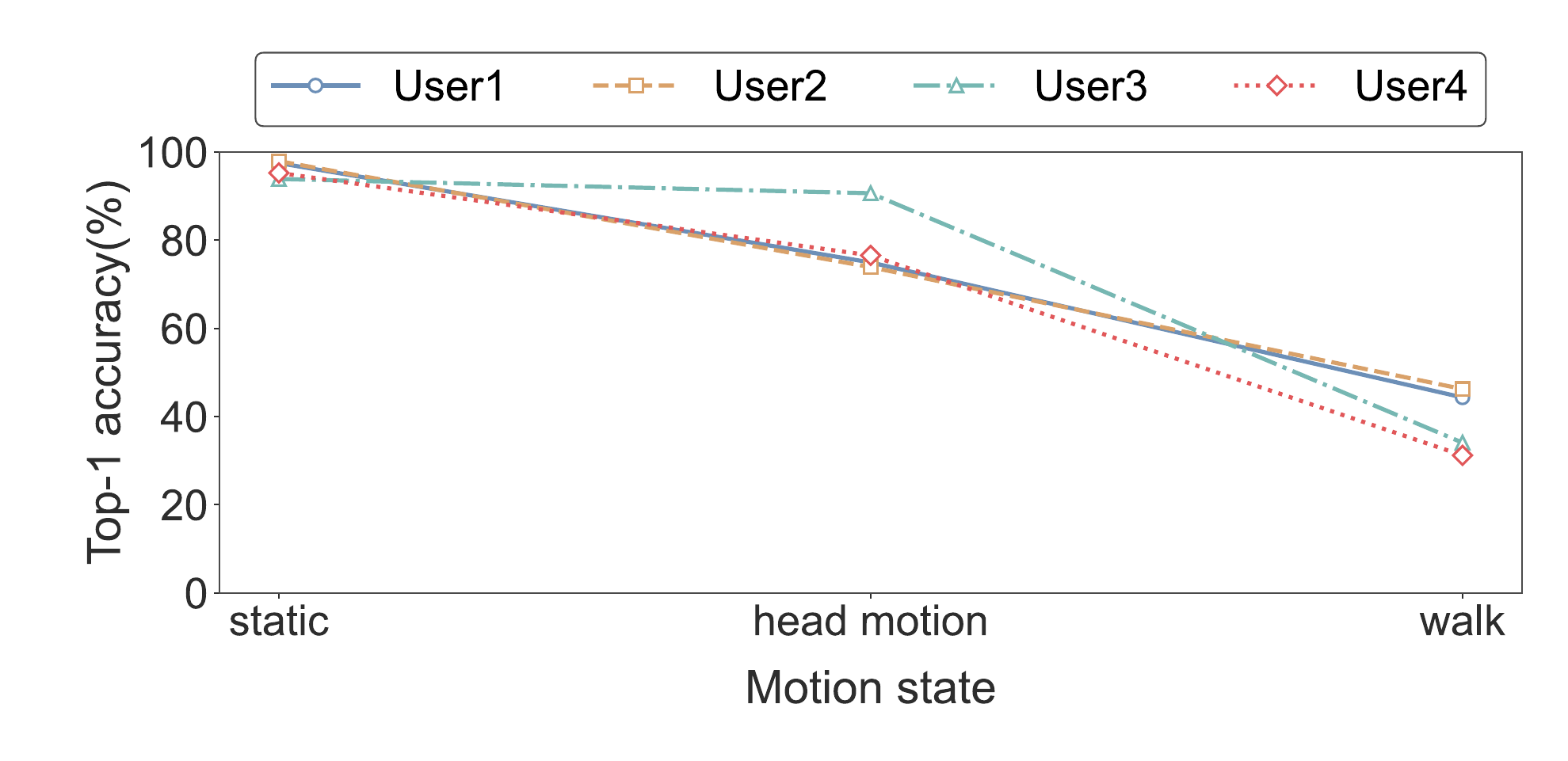}
        \caption{Top-1 accuracy across body-motion conditions}
        \Description{Four participant trajectories compare Top-1 accuracy across three motion conditions. Stationary accuracy is highest. Head-motion accuracy varies across participants, while walking reduces each participant's accuracy to below 50 percent.}
        \label{fig:body-motion}
    \end{subfigure}
    \hfill
    \begin{subfigure}[t]{0.48\linewidth}
        \centering
        \includegraphics[width=\linewidth]{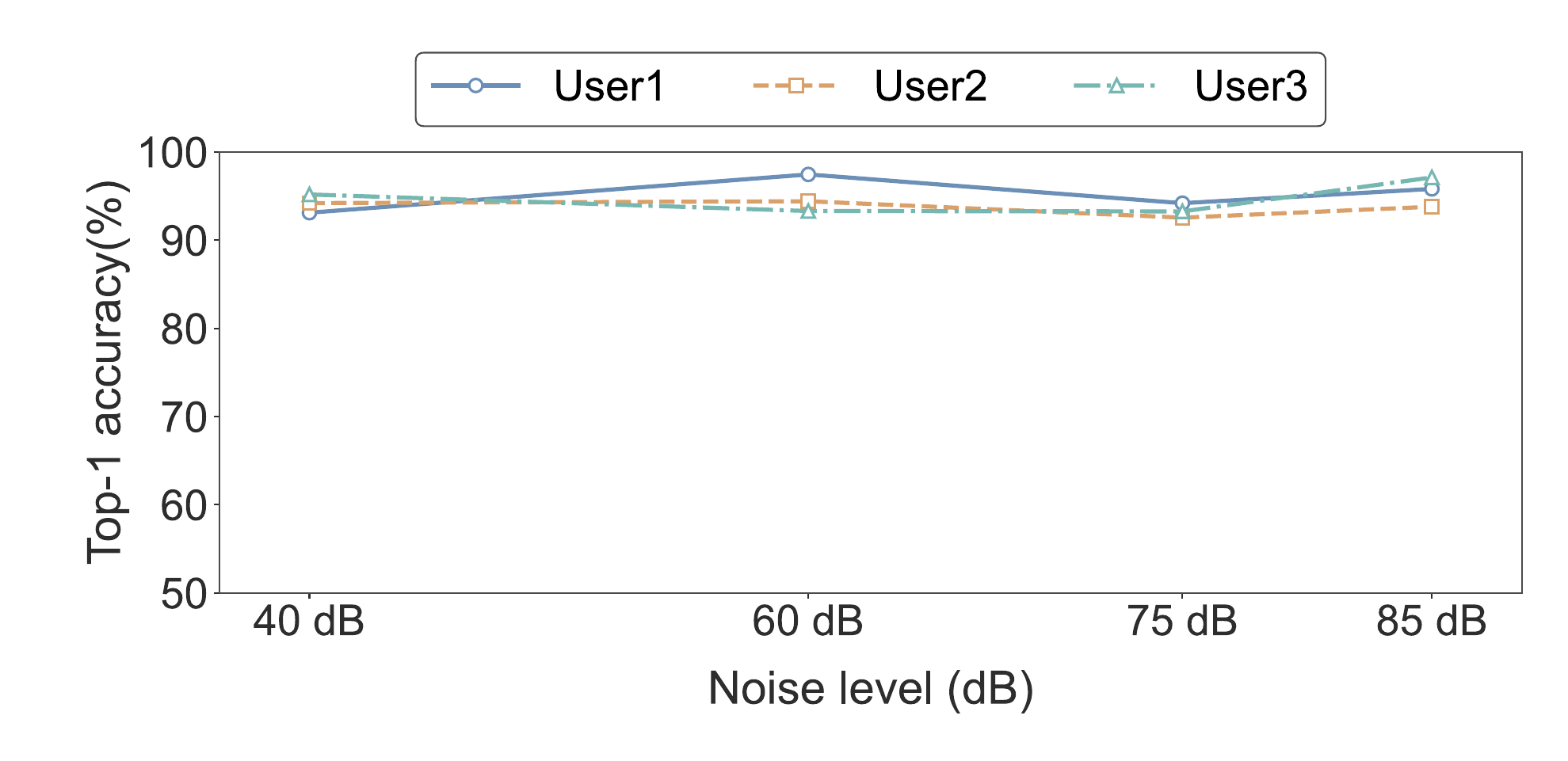}
        \caption{Top-1 accuracy under acoustic noise}
        \Description{The figure shows three participants' recognition accuracies at 40, 60, 75, and 85 dB. Each trajectory remains above 90 percent.}
        \label{fig:noise-result}
    \end{subfigure}
    \caption{Top-1 recognition accuracy under (a) stationary, head motion, and walking conditions for four participants and (b) acoustic noise at four sound levels for three participants. The motion tests use models fine-tuned separately for each type of movement. The acoustic noise tests use the same pretrained model for each participant across sound levels.}
    \Description{Two line plots show participant-level Top-1 accuracy. Four trajectories decline from stationary to head motion and walking, with walking below 50 percent. Three trajectories remain above 90 percent across acoustic-noise levels of 40, 60, 75, and 85 dB.}
    \label{fig:noise}
\end{figure}

\textbf{Concurrent Body Motion.} To assess the influence of concurrent body motion on \Systemname, we conducted an experiment with four participants, each completing the full set of 12 English commands. For each command, we collected 15 stationary recordings. For each participant, we also collected 15 recordings of head movement only and 15 of walking only, both performed at a natural, slow pace (around 0.8 m/s). We added the motion recordings to each participant's stationary command recordings to construct synthetic samples. Two copies of the participant's pretrained model were fine-tuned separately: one on samples containing head movement and the other on samples containing walking. For testing, we collected additional 15 recordings per command while participants silently mouthed commands during head movement, and 15 per command during walking. These recordings were evaluated with the corresponding fine-tuned model. Stationary recordings were evaluated directly with the original pretrained model. All four participants achieved their highest accuracy while stationary, as shown in Fig. \ref{fig:body-motion}. Head movement reduced accuracy to approximately 75--91\%, with substantial variation across participants. Walking produced the lowest accuracy for every participant, at approximately 31--47\%. The results show that concurrent movement, particularly walking, remains a limiting condition for \Systemname.

\begin{figure}[t]
    \centering
    \includegraphics[width=0.5\linewidth]{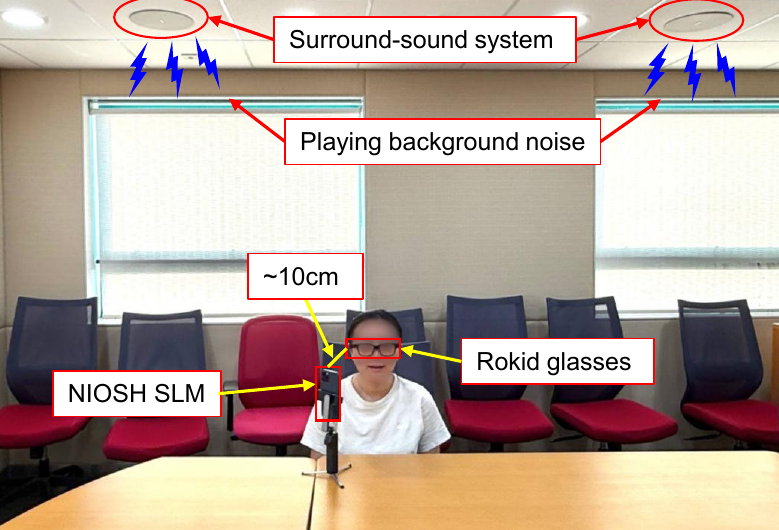}
    \caption{Illustration of silent mouthing during acoustic-noise playback.}
    \Description{A person wearing glasses is seated, silently mouthing words. About ten centimeters away, a smartphone is held in place by a stand and is monitoring the noise level near the glasses. Overhead, a surround-sound system is playing noise.}
    \label{fig:noise-setting}
\end{figure}

\textbf{Environmental Acoustic Noise.} We evaluated \Systemname under acoustic-noise playback with three participants, each completing the full set of 12 English commands. The experiment took place in a quiet meeting room, where a ceiling-mounted surround sound system played speech babble noise from NOISEX-92 to simulate ambient noise at approximately 40, 60, 75, and 85 dB(A). We measured the instantaneous sound level within 10 cm of the glasses using NIOSH SLM. Fig. \ref{fig:noise-setting} illustrates silent mouthing during acoustic-noise playback. Each participant provided 15 test recordings per command at each sound level. We evaluated all recordings with the participant's pretrained model without fine-tuning across all four levels. Fig. \ref{fig:noise-result} plots the Top-1 accuracy under acoustic noise. We observed that accuracy remained above 90.0\% for all three participants across all tested sound levels. Although accuracy fluctuated slightly across levels, it showed no consistent decline as playback level increased. These observations suggest that \Systemname maintained recognition performance under the tested acoustic-noise conditions.

\subsection{Comparison with Alternative Architectures}
\label{subsec:architecture comparison}

We compared \Systemname with three alternative architectures. DeepSpecCNN uses a deeper CNN to process spectral representations. FlatCNN concatenates segment spectrograms before convolution. FeatureConcatMLP classifies a concatenated statistical feature vector. Unlike the Stat ablation, which removes Wave and Spec while retaining the original statistical branch, FeatureConcatMLP increases network depth to achieve a parameter count comparable to or even greater than that of \Systemname. 

Table~\ref{tab:architecture} reports the results. Among the alternative architectures, FeatureConcatMLP had the highest mean at 86.9\% in English commands, while FlatCNN had the highest mean at 86.5\% in Mandarin commands. \Systemname exceeded these values by 8.3 and 8.8 percentage points, respectively. FeatureConcatMLP achieved 85.1\% for Mandarin, and FlatCNN achieved 86.4\% for English. DeepSpecCNN achieved 71.7\% for English and 75.0\% for Mandarin. The larger spectral CNNs did not recover the full model's accuracy in these experiments.

\begin{table}[t]
    \centering
\begin{tabular}{@{}p{0.49\linewidth}@{\hspace{0.02\linewidth}}p{0.45\linewidth}@{}}
\begin{minipage}[t]{\linewidth}
\vspace{0pt}
\caption{Architecture comparison. Parameter counts are reported for English and Mandarin models, respectively.}
    \label{tab:architecture}
\end{minipage} &
\begin{minipage}[t]{\linewidth}
\vspace{0pt}
\caption{Ablation results for different model components. W/o denotes ``without''.}
    \label{tab:module_ablation}
\end{minipage} \\[-6pt]
\begin{minipage}[t]{\linewidth}
\vspace{0pt}
\centering
    \small
    \setlength{\tabcolsep}{2pt}
    \begin{tabularx}{\linewidth}{@{}>{\raggedright\arraybackslash}Xrrr@{}}
        \toprule
        \textbf{Model} & \textbf{\# Parameters} & \textbf{English (\%)} & \textbf{Mandarin (\%)} \\
        \midrule
        \Systemname & 106,156/106,058 & $95.2\pm2.4$ & $95.2\pm2.8$ \\
        DeepSpecCNN & 212,028/211,930 & $71.7\pm14.0$ & $75.0\pm9.9$ \\
        FlatCNN & 219,372/219,274 & $86.4\pm15.4$ & $86.5\pm9.2$ \\
        FeatureConcatMLP & 116,812/116,682 & $86.9\pm5.2$ & $85.1\pm8.4$ \\
        \bottomrule
    \end{tabularx}
\end{minipage} &
\begin{minipage}[t]{\linewidth}
\vspace{0pt}
\centering
    \small
    \setlength{\tabcolsep}{2pt}
    \begin{tabularx}{\linewidth}{@{}>{\raggedright\arraybackslash}Xccc@{}}
        \toprule
        \textbf{Configuration} & \textbf{English(\%)} & \textbf{Mandarin(\%)} & \textbf{Overall(\%)} \\
        \midrule
        \Systemname & $95.2\pm2.4$ & $95.2\pm2.8$ & $95.2\pm2.6$ \\
        W/o TAS & $88.1\pm7.9$ & $91.7\pm4.3$ & $89.6\pm6.7$ \\
        W/o FACR & $93.5\pm3.7$ & $92.2\pm5.0$ & $92.9\pm4.3$ \\
        W/o TAS+FACR & $87.4\pm8.1$ & $91.0\pm5.5$ & $89.0\pm7.3$ \\
        \bottomrule
    \end{tabularx}
\end{minipage}
\end{tabular}
\end{table}

\subsection{Ablation Study}
\label{sec:ablation}

We evaluated the contributions of TAS and FACR modules through ablation experiments on \Systemname's variants without modular separation and combination. We also examined the three feature-extraction representation branches, abbreviated as Wave, Spec, and Stat. Results are reported as participant-level mean accuracies for the 20 English and 15 Mandarin participants. Unless otherwise noted, accuracy changes are measured in percentage points relative to the full \Systemname model. Table~\ref{tab:module_ablation} reports the results. Accuracy differences are calculated from unrounded values.

\textbf{TAS Ablation.} The variant without TAS replaced the extracted articulation intervals with the complete 10-second recording. Mean accuracy decreased from 95.2\% for \Systemname to 89.6\%, a reduction of 5.6 percentage points, as shown in Table~\ref{tab:module_ablation}. The overall participant-level SD also increased from 2.6 to 6.7 points. In this comparison, using extracted articulation intervals was associated with higher mean accuracy and less variation across participants.

\textbf{FACR Ablation.} Removing FACR reduced mean accuracy from 95.2\% to 92.9\%, a decrease of 2.3 percentage points. The decrease was 1.7 points for English commands, while the decrease was 3.1 points for Mandarin commands. The overall participant-level SD increased from 2.6 to 4.3 percentage points. Thus, FACR contributes to the improvement of the group means, with a smaller difference in accuracy than TAS.

\textbf{MCRI Ablation.} We trained single-branch variants and all pairwise branch combinations. Table~\ref{tab:branch_ablation} reports their performance in terms of participant-level mean accuracy. Among the single-branch variants, Stat had the highest mean in both language groups compared with Wave and Spec, at 83.2\% for English and 81.6\% for Mandarin. Wave achieved a similar mean of 82.8\% for English, whereas Spec alone achieved 73.4\%. Wave+Stat was the strongest two-branch configuration, reaching 89.8\% for English and 90.8\% for Mandarin. Adding Spec in the full model increased the results by 5.4 and 4.4 points for English and Mandarin, respectively. Spec+Stat also fell below the full model by 6.8 points for English and 7.2 points for Mandarin. Removing Stat produced the largest decrease. Spec+Wave achieved 72.1\% for English and 73.0\% for Mandarin, corresponding to decreases of 23.1 and 22.3 points, respectively. This combination did not exceed Spec alone in either group. The branch ablation results suggest that the full model achieved the highest mean in both groups and Stat was particularly important in the tested architecture.
\begin{table}[t]
    \centering
    \begin{tabular}{@{}p{0.42\linewidth}@{\hspace{0.02\linewidth}}p{0.56\linewidth}@{}}

        \begin{minipage}[t]{\linewidth}
            \vspace{0pt}
            \caption{Branch ablation results.}
            \label{tab:branch_ablation}
        \end{minipage}
        &
        \begin{minipage}[t]{\linewidth}
            \vspace{0pt}
            \caption{Processing latency on the glasses (in milliseconds).}
            \label{tab:latency}
        \end{minipage}
        \\[-6pt]

        \begin{minipage}[t]{\linewidth}
            \vspace{0pt}
            \centering
            \small
            \setlength{\tabcolsep}{2pt}
            \begin{tabularx}{\linewidth}{@{}
                >{\hsize=0.9\hsize\linewidth=\hsize\raggedright\arraybackslash}X
                >{\hsize=1.05\hsize\linewidth=\hsize\centering\arraybackslash}X
                >{\hsize=1.05\hsize\linewidth=\hsize\centering\arraybackslash}X
                @{}}
                \toprule
                \textbf{Variant} & \textbf{English(\%)} & \textbf{Mandarin(\%)} \\
                \midrule
                \Systemname & $95.2\pm2.4$ & $95.2\pm2.8$ \\
                Spec only & $73.4\pm9.1$ & $75.3\pm7.6$ \\
                Wave only & $82.8\pm11.6$ & $78.7\pm15.0$ \\
                Stat only & $83.2\pm8.8$ & $81.6\pm9.7$ \\
                \midrule
                Wave+Stat & $89.8\pm4.9$ & $90.8\pm5.7$ \\
                Spec+Stat & $88.5\pm4.9$ & $88.1\pm5.5$ \\
                Spec+Wave & $72.1\pm13.7$ & $73.0\pm11.3$ \\
                \bottomrule
            \end{tabularx}
        \end{minipage}
        &
        \begin{minipage}[t]{\linewidth}
            \vspace{0pt}
            \centering
            \footnotesize
            \setlength{\tabcolsep}{3pt}
            \begin{tabularx}{\linewidth}{@{}l
            >{\centering\arraybackslash}X
            >{\centering\arraybackslash}X
            >{\centering\arraybackslash}X
            @{}}
                \toprule
                \textbf{Stage}
                & \makecell{\textbf{One}\\\textbf{word}}
                & \makecell{\textbf{Two}\\\textbf{words}}
                & \makecell{\textbf{Three}\\\textbf{words}} \\
                \midrule
                File Access
                & $2.009\pm0.397$
                & $2.251\pm1.065$
                & $2.685\pm1.042$ \\
                CSV Parsing
                & $93.594\pm2.783$
                & $93.350\pm3.194$
                & $105.525\pm2.257$ \\
                EMD Process
                & $40.988\pm0.501$
                & $39.311\pm0.615$
                & $39.568\pm0.458$ \\
                Segmentation
                & $9.208\pm0.178$
                & $9.173\pm0.124$
                & $7.659\pm0.166$ \\
                Tensor Construction
                & $9.418\pm0.217$
                & $13.395\pm0.258$
                & $22.349\pm0.426$ \\
                Feature Extraction
                & $1.745\pm0.119$
                & $2.653\pm0.273$
                & $3.555\pm0.399$ \\
                Inference
                & $6.415\pm0.267$
                & $6.524\pm0.289$
                & $6.560\pm0.335$ \\
                \midrule
                Total
                & $163.641\pm2.744$
                & $166.922\pm3.372$
                & $188.174\pm2.424$ \\
                \bottomrule
            \end{tabularx}
        \end{minipage}

    \end{tabular}
\end{table}

\subsection{Oral Actions for Activation}
\label{subsec:activity-recognition}

We explored oral actions as a possible hands-free way to enter recognition mode. As an initial test, a threshold detector assessed whether recordings of jaw clenching, coughing, and mouth opening and closing (abbreviated as MOC) could be rejected as command articulation. We collected 15 recordings per activity. As in TAS, the strongest spectral energy peak defined a candidate segment, with the full recording used when no suitable segment was available. The detector compared candidate RMS and spectral features with fixed thresholds, together with low-frequency features computed over the recording. We manually selected thresholds from an exploratory comparison with command articulation. A candidate was rejected when any primary rule was triggered. The detector rejected 44 of the 45 recordings, giving a rejection rate of 97.8\%. This separation suggests exploring short, randomly selected sequences of distinguishable oral actions for activation. Testing complete sequences during everyday use would be necessary to determine whether they reduce accidental activation.

\subsection{On-Device Processing Cost}
\label{subsec:on-device-performance}

The practical deployment of \Systemname is also affected by on-device processing latency and power consumption. To evaluate these costs, we deployed the processing pipeline on the native Rokid Glasses running Android 12 on a 64-bit ARM platform. Inference used the ONNX Runtime 1.22.0 CPU Execution Provider.

\textbf{Processing Latency.} We measured processing time from access to a recorded IMU file through the completion of inference, excluding the 10-second acquisition window. The processing pipeline includes CSV parsing, signal conditioning and segmentation, tensor construction, feature extraction, and inference. We benchmarked one-, two-, and three-word commands, with 20 warmup iterations followed by 100 measured executions per command length. Table~\ref{tab:latency} reported the results. We observed that the mean processing time ranged from 163.641 ms for one-word commands to 188.174 ms for three-word commands. Inference only took approximately 6.4--6.6 ms. Tensor construction increased from 9.418 ms for the one-word command to 22.349 ms for the three-word command. CSV parsing was the largest measured stage, at approximately 93--106 ms.

\textbf{Power Consumption.} We measured battery-side system power while \Systemname completed 300 recognition workflows at 1 Hz over 300 s. USB power was disconnected, and wireless ADB remained enabled. Power was estimated from current and voltage readings provided by the device's built-in MP2724/BMS fuel gauge. We measured idle power immediately before and after the workload. Each condition included a 60-second warmup and a 300-second measurement window, with readings collected at a nominal 1-second interval. We discarded the first 30 s of each measurement window before averaging. The two idle measurements were 443.10 and 431.97 mW. Their mean, 437.54 mW, served as the matched baseline. Mean incremental system power during the workload was 22.91 mW. Each workflow replayed a prerecorded CSV and performed file reading, parsing, resampling, filtering, segmentation, feature construction, normalization, and inference. The measurement excluded live sensor acquisition and data transmission.

\textbf{CPU and Memory Usage.} We measured CPU and memory usage separately while the same workflow ran continuously without pacing. Process CPU utilization was calculated from process CPU time increments divided by aggregate device CPU time increments. Mean utilization was 32.95\% of the device's total four-core capacity, equivalent to 131.78\% on a single-core basis. We estimated memory usage using Android \texttt{dumpsys meminfo} snapshots, scheduled at nominal 30-second intervals. Median total proportional set size (PSS) was 68.29 MiB, and peak PSS was 71.75 MiB.

\section{Related Work}

\subsection{Input Methods for Smart Glasses}

Commercial smart glasses commonly provide touch and button controls for device functions~\cite{HowControlXiaomi, HowUseButtons2023}. Research prototypes extend contact-based input beyond these controls. FingerGlass recognizes finger identity and gestures from images captured by a fingerprint sensor on the temple arm~\cite{xuFingerGlassEnhancingSmart2025}. These approaches provide deliberate command input through contact with the glasses.

Head and facial actions offer alternatives when users' hands are occupied. GlassGesture explores head input gestures for smart glasses~\cite{yiGlassGestureExploringHead2016}, while EyeGesener recognizes eye gestures by acoustic sensing~\cite{sunEyeGesenerEyeGesture2024}. Gaze \& Tongue combines gaze-based selection with tongue gestures sensed through IMU, PPG, and EEG recordings~\cite{gemiciogluGazeTongueSubtle2023}. Inertial facial input can also support symbolic communication. MorsEar maps taps and other gestures near the ear into Morse characters~\cite{chughMorsEarGeneralizableLowResource2026}. In contrast, \Systemname uses silently mouthed phrases from a command set as the input action.

\subsection{Facial Sensing and Silent Speech Interfaces}

Electrical and optical sensors capture facial activities through different modalities. Dong et al. use dry EMG electrodes to recognize lip movements associated with normal and silent speech~\cite{dongElectromyogramBasedLipReadingUnobtrusive2023}. Tang et al. integrate textile EMG electrodes into headphone earmuffs for silent speech recognition~\cite{tangWirelessSilentSpeech}. Optomyography offers an optical measurement of facial movement. Kiprijanovska et al. use OMG sensors mounted with smart glasses to recognize facial expressions~\cite{kiprijanovskaSmartGlassesFacial2023}.

Acoustic systems sense articulation by measuring changes in reflected signals. EchoSpeech places acoustic sensors on eyewear to capture facial motion during silent speech~\cite{zhangEchoSpeechContinuousSilent2023}. EarSSR~\cite{sunEarSSRSilentSpeech2024} and EarCommand~\cite{jinEarCommandHearingYour2022} instead observe changes inside the ear. M$^{2}$SILENT studies silent speech interaction in shared spaces using multidirectional speakers~\cite{zhouM2SILENTEnabling2025}. The sensing location and acoustic path determine how each system observes articulation.

Acoustic facial sensing has also been used for identification and speech verification. SonicID places speaker-microphone pairs on a glasses prototype to scan facial structure for user identification~\cite{liSonicIDUserIdentification2024}. F$^{2}$Key uses a commercial headphone configuration to link acoustic observations of facial activity with speech for security verification~\cite{duanF2KeyDynamically2024}. In contrast, \Systemname investigates whether commercial smart glasses with a built-in IMU at the frame can capture motion associated with silent articulation.

\subsection{Inertial Sensing of Facial and Speech Motion}

Motion sensors in headsets can capture subtle movements associated with speech. Face-Mic uses facial dynamics recorded by AR/VR motion sensors to infer speech and speaker information~\cite{shiFaceMicInferringLive2021}. Earphone motion sensors have likewise been investigated for live speech recognition~\cite{caoLiveSpeechRecognition2024}, while VibVoice uses bone-conducted vibration to enhance speech on head-mounted wearables~\cite{heBoneConductedVibrationSpeech2023}. Speech-associated motion can also support identity verification, as explored by Jawthenticate~\cite{srivastavaJawthenticateMicrophonefreeSpeechbased2023} and SAFARI~\cite{zhangSAFARISpeechAssociatedFacial2024}. Beyond speech-related motion, work on vital-sign harmonics extends inertial authentication to periodic physiological vibrations captured by XR headsets~\cite{zhangHarnessingVitalSign2025}.

MuteIt is closely related to silent command recognition. It places a first IMU near the temporomandibular joint to capture jaw motion and uses a second IMU as a reference for head motion~\cite{srivastavaMuteItJawMotion2022}. \Systemname instead uses a single IMU at its fixed position in commercial smart glasses, where articulation signals are sensed indirectly through motion transmitted to the frame. Both articulation and background motions are captured through the same sensor stream, since there is no separate reference IMU.

\subsection{Articulation Segmentation and Representation}

Silent speech systems represent sensed activity at different levels. As mentioned above, MuteIt uses jaw motion to identify syllabic and partial phonetic structure before recovering command words~\cite{srivastavaMuteItJawMotion2022}, while EarSSR detects deformation events from changes in acoustic energy and extracts features for recognition~\cite{sunEarSSRSilentSpeech2024}. Moreover, Shafiq et al. use IMU data for speech activity detection in a system that recognizes speech from EMG measurements~\cite{shafiqFusionEMGIMU2024}.

In contrast, the temporal coordination described by AP~\cite{browmanArticulatoryPhonologyOverview1992, fowlerCoordinationCoarticulationSpeech1993} motivates our treatment of a command as an evolving motion pattern. \Systemname segments this pattern according to the user's phrasing. It retains the sequence of intervals and combines their waveforms with spectral representations and statistics of energy distribution within and across intervals. This approach supports command recognition from the partial mechanical signal captured by an IMU at the glasses frame.

\section{Limitations and Future Work}

\textbf{Model Adaptation over Time.} \Systemname currently trains a separate model for each participant. The evaluation uses a random split of recordings collected over three sessions, including the removal and replacement of the glasses between sessions. Longer deployments may introduce changes in fit or articulation that are not captured by this protocol. Evaluating on later sessions would help determine how often a model needs updating. 

Transfer learning or adaptation using a few new recordings could reduce the training data required from each user.

\textbf{Recognition during Body Movement.} Concurrent body movement remains a major limitation. During the motion experiment, walking reduced accuracy to approximately 31--47\% across four participants, despite fine-tuning with synthetic samples formed by adding motion recordings to stationary command recordings. Training on commands collected during actual movement could better capture the interaction between articulation and body motion. Another direction is to use an additional IMU to estimate the current motion condition and distinguish command activity from movement transmitted through the glasses frame, while it requires support from smart-glasses vendors.

\textbf{Activation and Continuous Recognition.} The current interface uses a light tap on the glasses to start a session of 15 recordings, each lasting 10 seconds, with intervals between successive recordings. Short sequences of oral actions offer a possible activation method for future deployment. Our exploratory detector rejected 44 of 45 recordings of other oral activities, providing initial evidence for separating these actions from command articulation. Developing the interface requires identifying the individual actions and evaluating complete sequences during ordinary use. Long recordings would allow false activations and missed activations to be measured. Incremental segmentation could also allow recognition to begin as articulation unfolds.

\textbf{Deployment Evaluation.} The current implementation was evaluated on one glasses model, with acoustic noise tests limited to speech babble playback. Testing on other devices in everyday acoustic environments would help assess how changes in frame structure and IMU placement affect recognition. Such deployments would also provide a setting to measure the complete interaction during sustained use. The current processing measurements used prerecorded files, and the power experiment excluded live sensor acquisition and data transmission. Including these operations would give a fuller account of the system's effect on battery life.

\section{Conclusion}

\Systemname recognizes silently mouthed commands using the IMU built into commercial smart glasses. The system extracts articulation intervals, recalibrates the sensing channels, and combines temporal, spectral, and statistical representations for command classification. We implemented this system on Rokid Glasses and evaluated participant-specific models for separate English and Mandarin command sets. Mean Top-1 accuracy was 95.2\% for English and 95.2\% for Mandarin. Ablation results showed lower accuracy without articulation segmentation or channel recalibration, and the complete model outperformed the tested alternatives. On the glasses, processing a recorded input took approximately 164--188 ms, excluding acquisition. These results demonstrate the feasibility of leveraging motion transmitted to a glasses frame and captured by the IMU for silent command recognition.

\bibliographystyle{ACM-Reference-Format}
\bibliography{references}

\appendix

\end{document}